\pdfoutput=1
\documentclass[11pt,a4paper]{article}
\usepackage[T1]{fontenc}
\usepackage[utf8]{inputenc}
\usepackage{lmodern}
\usepackage[a4paper,margin=2.4cm]{geometry}
\usepackage{amssymb}
\usepackage{graphicx}
\usepackage{booktabs}
\usepackage{tabularx}
\usepackage{listings}
\usepackage{xcolor}
\usepackage[hidelinks]{hyperref}
\hypersetup{pdftitle={SYNAPSE: a browser-based platform for designing and running cognitive experiments in indoor-environment research}, pdfauthor={Puneet Tomar}}
\usepackage{xurl}
\usepackage{caption}
\usepackage{cite}
\usepackage{needspace}
\newcommand{\SwVersion}{2.3.0}
\newcommand{\SwVersionDOI}{10.5281/zenodo.24733875}
\newcommand{\SwConceptDOI}{10.5281/zenodo.23768059}
\newcommand{\PaperScripts}{folder \texttt{paper/} of the source code repository and of the archived release}

\begin{document}

{\LARGE\bfseries SYNAPSE: a browser-based platform for designing and running cognitive experiments in
indoor-environment research\par}
\vspace{10pt}
{\large Puneet Tomar$^{1,2,*}$\par}
\vspace{4pt}
{\small
$^{1}$Environmental Applied Physics Lab at CIRIAF, Department of Engineering, University of Perugia, Perugia, Italy\\
$^{2}$Department of Environmental and Resource Engineering, Technical University of Denmark, Kongens Lyngby, Denmark\par}
{\let\thefootnote\relax\footnotetext{$^{*}$Corresponding author: Puneet Tomar,
\href{mailto:puneet.tomar@unipg.it}{puneet.tomar@unipg.it}; ORCID:
\href{https://orcid.org/0000-0002-5168-5471}{0000-0002-5168-5471}.}}

\section*{Abstract}
Studies of how indoor environments affect occupants combine cognitive tasks and questionnaires with environmental and
physiological measurements, in climate chambers as well as in field laboratories and offices. General-purpose experiment
software can implement each part of such a session, but the session-level logic must be programmed anew for every
study: the sequence of tasks and questionnaires, display and sound that change with the environmental condition, and a
time-stamped record of every step for alignment with sensor data. SYNAPSE is an open-source platform that packages this
logic in the web browser, as a single-page application in plain JavaScript modules with no build step, server or runtime
dependencies. Sessions are declarative JSON protocols, built without programming from messages, rest baselines,
questionnaires and nine cognitive-task paradigms of four types (n-back, Stroop, flanker
and visual judgement). Conditions entered at the start of a session select the screen theme and the soundscape of each
step and are stored with every trial; trial lists come from a recorded random seed; each session is exported as tidy CSV
tables with a JSON record of protocol, seed and software version. The platform ships the 15-step session
of the SYNAPSE study on warm and cool LED lighting and urban soundscapes. A check of the trial generators over
10{,}000 seeds found no rule violation; substitutes for the non-redistributable soundscapes match the per-channel
1/3-octave band levels of the recordings within 2.3~dB but not the correlation between channels; and
end-to-end tests pass in Chromium, Firefox and WebKit. Alignment with other recordings relies on the computer clock, and
stimulus timing has not been validated with external hardware, which limits use for millisecond-level measurements.

\textbf{Keywords:} human-computer interaction; behavioural experiments; experiment builder; indoor environmental
quality; cognitive tasks; web browser; reproducibility; occupant studies; soundscapes; open-source software

\section*{Introduction}

Indoor environmental quality (IEQ) research asks how thermal, air-quality, lighting and acoustic conditions affect the
comfort, health and performance of occupants. Occupants experience these domains together, and reviews of combined
exposures call for experiments in which several domains are controlled or monitored at the same time and several kinds
of response are recorded\cite{Torresin2018,Schweiker2020}. Occupant-centric building operation adds the need for occupant
data that can be aligned with building-side measurements\cite{OBrien2020}. Cognitive performance is a central outcome in such work\cite{WargockiWyon2017,AlHorr2016}. It is usually measured with standard paradigms such as the n-back\cite{Kirchner1958,Owen2005}, Stroop\cite{Stroop1935} and
flanker\cite{Eriksen1974} tasks, combined with questionnaires on the perceived environment and the participant's state.

General-purpose experiment software is mature. PsychoPy\cite{Peirce2019}, jsPsych\cite{deLeeuw2015},
lab.js\cite{Henninger2022}, PsyToolkit\cite{Stoet2017} and hosted services such as Gorilla\cite{AnwylIrvine2020} support a
wide range of paradigms, and their timing has been compared systematically\cite{Bridges2020,AnwylIrvine2021}. Each of
them can implement the elements of an IEQ session, and PsychoPy Builder and lab.js can do so without programming. The
session-level logic, however, must be assembled and configured anew for every study:
\begin{itemize}\setlength{\itemsep}{0pt}
\item a whole session of tasks and questionnaires, in an order that is fixed or varied between sessions;
\item display settings and sounds that change with the environmental condition, including a soundscape that plays
during specific rounds;
\item a record of when each step started and ended, so that responses can be aligned with environmental and
physiological recordings;
\item operation on ordinary laptops in a test room, often without a reliable network, with participant data kept on the
test computer.
\end{itemize}
The SYNAPSE platform packages this logic for IEQ studies, so that it is configured rather than programmed and is recorded
with every session. It is an interactive system with two groups of users: researchers, who design and run sessions in a
no-code interface and control them through a menu that participants do not see, and participants, who see only the
tasks and questionnaires. Its design aims to reduce both the effort of setting up a study and the undocumented
deviations that arise when sessions are assembled by hand, such as those described below for version~1.

The platform was developed for the SYNAPSE study (Synergistic Neurophysiological Assessment of Perception in Sensory
Environments), carried out at the Technical University of Denmark in June 2025\cite{Protocol2026,Dataset2026}. Ten adults
each completed two sessions, under warm and under cool LED lighting. Each session had two rounds of cognitive tasks, each followed by a questionnaire, under two soundscapes played over headphones, while EEG, wrist physiology, facial thermography and room conditions were
recorded. The first version of the platform (version~1) consisted of static web pages that presented the tasks, embedded
the questionnaires as online forms and submitted every response to an online form. All 8{,}172 analysable
trials and all questionnaire answers of the 20 sessions in the published dataset\cite{Dataset2026} were collected with
version~1.

The study also showed what version~1 lacked, as documented with the dataset\cite{Dataset2026}:
\begin{itemize}\setlength{\itemsep}{0pt}
\item task settings were changed between workstations without being recorded;
\item the soundscapes were played from a separate device, and their change was not time-stamped;
\item the questionnaires were anonymous and had to be linked to participants by their timing;
\item responses depended on an online service.
\end{itemize}
Version~2, presented here, is a re-implementation that keeps the stimuli, task rules, timings and questionnaire items of
version~1 and adds what the study lacked: a no-code designer, a declarative protocol format, conditions that control the
screen theme and the soundscape, seeded and recorded randomisation, local storage with export, a complete event log and
automated tests. This article describes version~\SwVersion{}.

\section*{Methods}

\subsection*{Implementation}

\begin{figure}[t]
\centering
\includegraphics[width=\textwidth]{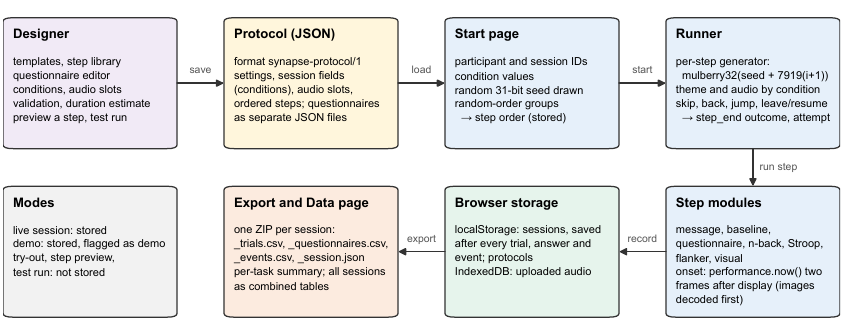}
\caption{Components of SYNAPSE and flow of data. Everything runs in the browser; data stay on the computer until they
are exported.}
\label{fig:arch}
\end{figure}

The SYNAPSE platform is a single-page web application written in plain JavaScript (ECMAScript) modules (23 modules,
2{,}289 non-blank lines) with a hand-written style sheet. It has no build step and no runtime dependencies, and it
requests nothing but its own files. Any static web server can therefore serve it, including a local server on a laptop
and the public deployment at \url{https://synapse.ptomar.com}. Figure~\ref{fig:arch} shows the components and the flow
of data.

\textbf{Protocols.} A protocol is a JSON document (format \texttt{synapse-protocol/1}) that holds:
\begin{itemize}\setlength{\itemsep}{0pt}
\item general settings (timer visibility, behaviour at a time limit, keyboard responses, audio playback and volume,
theme);
\item the session fields that the researcher enters before each session, called conditions in the interface;
\item named audio slots, each mapping the values of a condition to a sound;
\item an ordered list of steps, each with a type and its parameters.
\end{itemize}
Questionnaires are separate JSON documents referenced by questionnaire steps, or are embedded in the step. The
designer's forms are generated from a schema of the step types with their parameters, defaults and ranges. A validator
checks the structure, the step identifiers and the soundscape references of a protocol when it is saved or imported.

\textbf{Session start and randomisation.} On the start page the researcher chooses a protocol and enters the participant
and session codes and the condition values. When the session starts, a 31-bit seed is drawn at random and stored with the
session. Steps assigned to the same random-order group are shuffled with this seed, and the resulting step order is
stored. Each step then receives its own mulberry32 pseudo-random generator, seeded with the session seed plus
$7919(i+1)$ for the step at position $i$ (with a separate stream for practice trials). Lists are shuffled with the Fisher--Yates algorithm\cite{Durstenfeld1964}. The mulberry32 generator has a 32-bit state and a period of $2^{32}$; this is ample for shuffling lists of a few hundred items, but it is not a cryptographic generator, and two sessions whose seeds differ by a multiple of 7919 share step streams at shifted positions. Trial lists are therefore reproducible from the stored seed. A restarted step repeats its list, so a participant who resumes a session sees the same sequence again.

\textbf{Runner.} The runner executes the steps in order. Each step is run by a step module (message, baseline,
questionnaire, n-back, Stroop, flanker or visual). The runner gives every step its own \texttt{AbortController} and races
the step against the abort signal, so that navigation by the researcher ends a step cleanly at any moment. The screen
theme of the session and the soundscape of each step are resolved from the condition values. Every step ends with a \texttt{step\_end} event
whose detail records the outcome: completed, continue, timeout, skip, back, jump to a step, exit or error.

\textbf{Timing.} Stimulus onset is time-stamped with \texttt{performance.now()} in the second animation-frame callback
after the stimulus has been inserted, that is, about one display frame (16.7~ms at 60~Hz) after the frame in which it is
first rendered. Depending on the compositor and the display, response times can therefore be biased short by up to about
one frame, in addition to display and input latencies; the response itself is time-stamped when its event handler runs. Image stimuli (the emotional-word Stroop and the visual
tasks) are pre-loaded when the step starts and are shown only after they have been decoded. The n-back stimulus fades in over 140~ms from 30\% opacity, unless the operating system requests reduced motion, and its onset is the first frame of the fade-in. Text and emoji are drawn with the fonts of the operating system, so their appearance differs between computers. Response times are measured from onset; responses are
accepted only after onset, and repeated key presses are ignored. Trials and events carry the local wall-clock time with
its offset from UTC and the time elapsed in the session, which excludes the interval before a resume; questionnaire
answers carry the local time. The times of a trial are taken at the response, so its onset lies one response time
earlier.

\textbf{Storage and export.} The session record is written to the browser's \texttt{localStorage} after every event,
trial and answer, so that a closed tab or a crash loses at most the current trial or an unsubmitted questionnaire page. Uploaded audio files are kept in
IndexedDB. The export module writes one uncompressed ZIP archive per session with four files
(Table~\ref{tab:files}). The Data page lists the stored sessions with a per-task summary (trials, percentage correct,
median response time of correct responses). It also downloads the listed sessions as combined tables, one each for
trials, questionnaire answers and events, together with each session's JSON record; demo sessions are included only when
they are shown.

\begin{table}[t]
\small
\caption{Files exported for each session.}
\label{tab:files}
\begin{tabularx}{\textwidth}{@{}lX@{}}
\toprule
File & Content \\
\midrule
\texttt{\_trials.csv} & One row per trial: participant, session, step, attempt, phase (practice or main), trial number,
stimulus and task-specific columns (for example word, ink, emoji, valence, flanker condition, image and its
\texttt{key\_validity}), correct response, response, response key (key, click or typed), accuracy, response time, the
step's soundscape and whether the application played it, local time and elapsed session time of the response, and one
\texttt{field\_<name>} column per condition. \\
\texttt{\_questionnaires.csv} & One row per answer: step, attempt, questionnaire, item identifier, answer text, numeric
code (for single-choice, drop-down and rating items) and the time taken for the questionnaire page. \\
\texttt{\_events.csv} & Step starts and ends; the outcome of each step, which includes navigation by the researcher;
restarts, the soundscape of each step, time limits reached, resumptions, audio problems and image loading errors; each
with local time and elapsed session time. \\
\texttt{\_session.json} & Format \texttt{synapse-session/1}, application version, participant, session, condition values,
the complete protocol as run, the step order, the seed, status, attempts per step, start and end times, and the browser
environment (user agent, language, time zone, screen and window size). \\
\bottomrule
\end{tabularx}
\end{table}

\textbf{Tasks.} Four task types are implemented with nine variants, using the stimulus sets and rules of the
SYNAPSE study:
\begin{itemize}\setlength{\itemsep}{0pt}
\item \emph{n-back} with letters or digits. Any subset of levels 1--5 can be chosen; the levels run in the order listed
(ascending when set in the designer), with a configurable target ratio. A target repeats the stimulus shown $n$ trials
earlier, non-targets never do, and the first $n$ trials cannot be targets.
\item \emph{Stroop}, in three variants; the response is the ink colour:
\begin{itemize}\setlength{\itemsep}{0pt}
\item colour words, each trial congruent with a configurable probability (zero in SYNAPSE);
\item colour words with an emoji: the word never matches the ink, and the emoji matches either the ink or the word, each
with probability 0.5;
\item emotional words: 30 word images (10 positive, 10 negative, 10 neutral), each shown once in every 30 trials, in
the same shuffled order in each cycle.
\end{itemize}
\item \emph{Flanker} with arrows (respond to the direction of the central arrow) or digits (respond to the parity of the
central digit). Congruent, incongruent and neutral trials (neutral flankers ``+'' or ``\#'') occur in equal numbers when
the number of trials is a multiple of three.
\item \emph{Visual judgement}: counting objects in 13 images (typed answer) and comparing two structures in 14 images
(same or different).
\end{itemize}
Fixation (n-back, Stroop and flanker) and inter-trial intervals, numbers of trials, practice trials with optional
feedback, time limits and the instruction text are parameters of each step. All tasks are self-paced: the stimulus stays
on screen until the response, and there is no response deadline. The pace of the trials, and with it the time spent
under each soundscape, therefore depends on the participant. In the built-in protocol, for example, the 180 n-back trials
take about 6~min at a response time of 0.7~s (500~ms fixation, 750~ms pause), longer than the 5-min time limit of the
step. Keyboard responses can be switched on or off
for the whole protocol; response buttons always work.

\textbf{Answer keys of the image tasks.} The answer keys of the counting and shape images are the targets used when the
images were made. An item review for the SYNAPSE dataset found that none of the 13 counting images has an unambiguous
count. Two shape images are the same file with opposite keys, and two others are the same file with the same key.
Each response is therefore stored with the item's \texttt{key\_validity}, and a visual step can be restricted to items
with a verifiable key (12 shape images, no counting images). Counting accuracy should not be read as a
performance measure without this review.

\textbf{Soundscapes.} Audio assigned to a step is played in a loop with a relative volume setting and continues while
consecutive steps use the same sound. The soundscape of each step is logged when the step starts and stored with every
trial. Playback can be switched off when the sound is delivered by another device, as it was in the SYNAPSE study; the
soundscape assigned by the protocol is then still recorded, marked as not played. The original recordings of the study
cannot be redistributed. The platform therefore ships stationary noise substitutes made by an included tool that
reproduces the long-term spectrum, the per-channel level and the interaural level difference of a recording (see Use
cases). Researchers can upload their own audio files; these are stored in the browser and must be added on each computer
that runs the protocol.

\textbf{Quality assurance.} Eleven unit tests (Deno) check the trial generators (n-back rules over many seeds,
Stroop and flanker rules, reproducibility from a seed), random-order groups, the mapping of conditions to soundscape and theme, the
validity of the built-in protocol and templates, the presence of all media files, the CSV and ZIP writers and the
duration estimate. Four end-to-end scenarios (Playwright) run in three browser engines: Chromium, Firefox
and WebKit (the engine of Safari), as built by Playwright, on macOS and, in continuous integration, on Linux. The scenarios:
\begin{enumerate}\setlength{\itemsep}{0pt}
\item run a protocol with every step type to the end, with keyboard and mouse responses, practice with feedback, a
randomised block, a time limit and an audio slot, and check the content of the exported archive;
\item navigate the demonstration with the step menu, the keyboard shortcuts and the progress bar, and check the combined
download;
\item build, preview and save a protocol in the designer;
\item run a try-out from the home page and check that nothing is stored.
\end{enumerate}
A continuous-integration workflow runs both test suites on every push to the main branch and on every pull request.

\subsection*{Operation}

\begin{figure}[t]
\centering
\includegraphics[width=\textwidth]{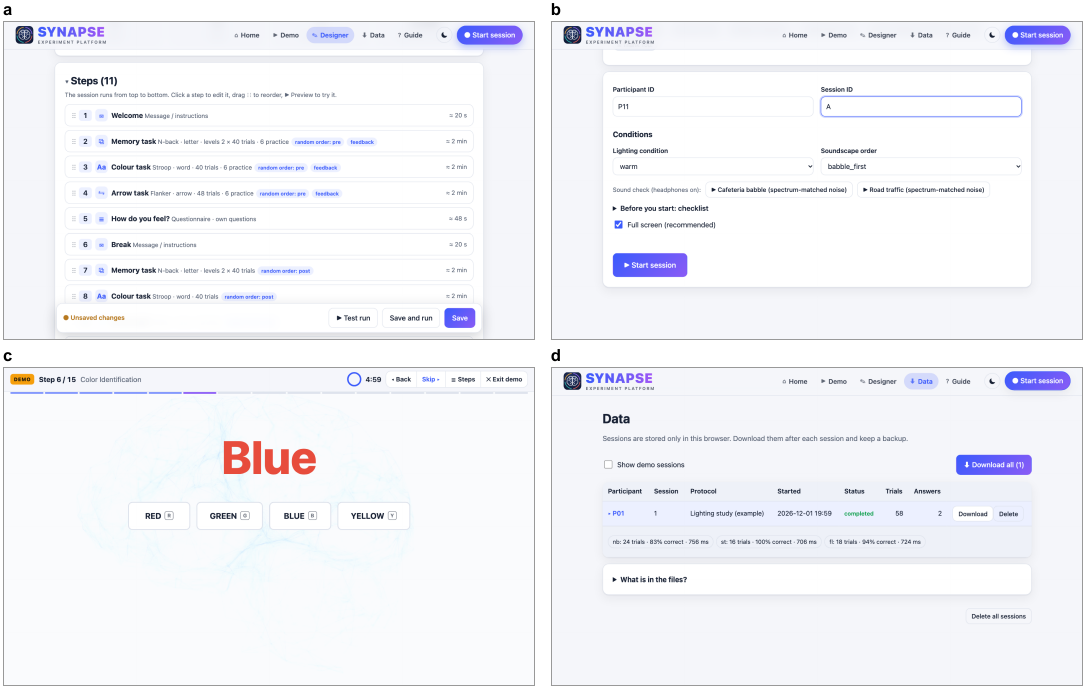}
\caption{Screens of version \SwVersion{}. (a)~Designer with the before/after template: step cards with random-order
groups, practice and feedback, and a questionnaire step. (b)~Start page: participant and session codes, conditions and
sound check. (c)~Word Stroop in the demonstration of the SYNAPSE session, over the dimmed background image set for the task steps. (d)~Data page after a short example session
completed by a test script, with the per-task summary.}
\label{fig:screens}
\end{figure}

\textbf{Requirements.} A current desktop browser and, for use without the public deployment, any static web server (for
example \texttt{python3 -m http.server} in the repository folder). The application cannot be opened directly from the
file system, because browsers block module loading from \texttt{file://} addresses. No installation, account or network
connection is needed when it is served locally. From the public deployment, a connection is needed throughout a
session, because images, questionnaires and sounds load step by step. Figure~\ref{fig:screens} shows the main screens.

\textbf{Designing an experiment.} The designer starts from one of five templates (blank, quick cognitive
battery, single task, before/after comparison, or the complete SYNAPSE session), a saved protocol or an imported file.
\begin{itemize}\setlength{\itemsep}{0pt}
\item Steps are added from a library, reordered by drag and drop, duplicated or removed. Each step card shows its main
parameters, practice and feedback; timing, instructions in any language, time limit, soundscape, background and
random-order group are under further options.
\item Questionnaires are edited in the browser with sections, required items, variable names and six item types:
single choice, drop-down, multiple choice, rating scale (2--11 points with end labels), number and free text. A
command-line converter imports the item definitions of existing Google Forms.
\item Conditions and their values are defined in the designer, with a shortcut that adds an order condition (AB/BA); assigning the orders evenly across participants is up to the researcher. Steps in a random-order group are shuffled independently in each session, which randomises their order but does not counterbalance it.
Audio slots choose a soundscape by condition.
\item The designer estimates the session duration and validates the protocol. It offers a preview of a single step and a
test run of the whole session, keeps an automatic draft, saves protocols in the browser and exports them as JSON files,
so that a protocol can be shared, archived or published with a study.
\end{itemize}

\textbf{Running a session.} On the start page (Fig.~\ref{fig:screens}b) the researcher selects the protocol, which is
shown with its steps and estimated duration. The page suggests the next participant and session codes, warns about
duplicates, and offers a sound check, a checklist and full-screen mode. The conditions select the screen theme (in SYNAPSE, dark under cool and light under warm lighting) and the soundscapes. Mapping the theme to the lighting condition makes the luminance of the display part of the manipulation; protocols can fix the theme instead. A step with a time limit shows a circular
timer that can be hidden. The limit counts from the start of the step, including its instructions, and starts again
when a step is restarted. When the limit is reached, the step either ends or shows a Continue button while the task goes
on and its trials are still recorded, as configured; a \texttt{time\_limit\_reached} event marks the moment.

In a live session the run bar shows the step counter and the progress bar, and its only control is a discreet researcher
menu (also opened with \texttt{Alt+M}) to skip a step, go back one step, jump to any step, or leave the session and
resume it later; each action needs a confirmation and is recorded as the outcome of the step it ends. A session
left or interrupted can be resumed from the home page at the step where it stopped. That step restarts from its first
trial with its attempt number incremented, and the trials of the earlier attempt are kept with their attempt number.
Analysts should therefore filter trials by attempt and by the time-limit event.

\textbf{Demonstration and try-outs.} A demonstration runs the complete SYNAPSE session with free navigation (Back, Skip,
a step menu and the progress bar). Its data are stored but flagged as demo, and hidden on the Data page by default, so
that the output files can be inspected. One-minute try-outs of each of the nine paradigms end with a score
card (trials, percentage correct, median response time). Like step previews and test runs in the designer, try-outs are
deleted when they end.

\textbf{After a session.} Data stay in the browser until the researcher downloads them from the Data page
(Fig.~\ref{fig:screens}d). A complete SYNAPSE session (627 trials, 87 questionnaire answers;
measured with fixation and pauses shortened to 10~ms and without practice trials, which add to the size) occupies about
311 thousand characters of browser storage. Browsers allow about 5~MiB of local storage per
site\cite{MDNStorage}, enough for about 16 such sessions; the application warns when the storage is
full. Sessions should be downloaded after each session and deleted once they are backed up.

\section*{Use cases}

\subsection*{The SYNAPSE session as a protocol}

\begin{figure}[t]
\centering
\includegraphics[width=\textwidth]{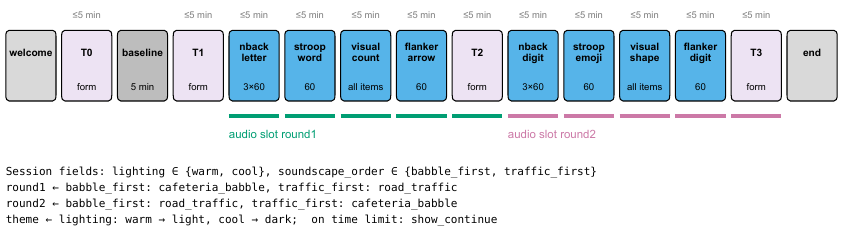}
\caption{The built-in SYNAPSE session protocol: steps with their trial numbers and time limits ($\le$5~min), the audio slot of each
step, and the conditions that select the soundscapes and the screen theme.}
\label{fig:protocol}
\end{figure}

The complete session of the SYNAPSE study is distributed as the built-in protocol
\texttt{synapse\_\allowbreak{}full\_\allowbreak{}session} (Fig.~\ref{fig:protocol}). Its 15 steps reproduce the main
configuration of the study:
\begin{itemize}\setlength{\itemsep}{0pt}
\item a welcome page, the pre-session questionnaire T0, a 5-min eyes-open baseline and the IEQ questionnaire T1;
\item round~1: n-back with letters, word Stroop, visual counting and arrow flanker; then the questionnaire T2;
\item round~2: n-back with digits, emoji Stroop, shape comparison and digit flanker; then the questionnaire T3 and an end page.
\end{itemize}
The soundscape of each round continues through the questionnaire that follows it.
The 67 questionnaire items were converted from the deployed forms of the study. Two conditions
define a session: the lighting and the soundscape order. The protocol maps them to the screen theme and to the soundscape
of each round. An abridged excerpt (``\ldots'' marks omitted keys):

\noindent\begin{minipage}{\linewidth}
\begin{lstlisting}
{ "format": "synapse-protocol/1", "id": "synapse_full_session", ...,
  "settings": { "on_timeout": "show_continue", "theme_field": "lighting",
                "theme_map": { "warm": "light", "cool": "dark" }, ... },
  "session_fields": [ { "id": "lighting", "options": ["warm", "cool"], ... },
                      { "id": "soundscape_order", "options": ["babble_first", "traffic_first"], ... } ],
  "audio_slots": { "round1": { "by": "soundscape_order",
                               "map": { "babble_first": "cafeteria_babble", "traffic_first": "road_traffic" } }, ... },
  "steps": [ ...,
    { "id": "nback_letter", "type": "nback", "variant": "letter", "levels": [1, 2, 3],
      "trials_per_level": 60, "target_ratio": 0.3, "fixation_ms": 500, "iti_ms": 750,
      "time_limit_s": 300, "audio": "round1", ... }, ... ] }
\end{lstlisting}
\end{minipage}

Running this protocol for a participant in the cool condition with the babble-first order produces a session in the dark
theme, with the babble substitute playing during round~1 and the traffic substitute during round~2. The order of all
steps, the seed and the soundscape of every step are recorded. A researcher who wants to study, for example, a thermal or
ventilation condition instead of lighting changes only the condition and its mappings. Tasks can be added or removed in
the designer without touching code.

The protocol is a re-implementation, not the code that collected the published data, and three differences matter when
new data are compared with the dataset:
\begin{itemize}\setlength{\itemsep}{0pt}
\item it reproduces the main configuration of the study (60 trials per n-back level and per flanker variant), not the
early and shortened configurations used in some sessions, which are documented in the dataset\cite{Dataset2026};
\item version~1 shuffled with a random comparator and no recorded seed, and time-stamped onset at the update of the page
rather than at the painted frame;
\item version~1 recorded non-numeric counting answers as missing, whereas version~2 asks for a number.
\end{itemize}
In addition, the soundscapes are spectrum-matched substitutes unless the laboratory supplies its own recordings. Two
background images of version~1 were replaced: one carried a third-party watermark and the other had no record of its
origin. The emotional-word images keep the spelling used in the study (including GOODLUCK and HUGGS), and the duplicate
shape images are kept and flagged as described above.

\subsection*{Verification of the trial generators}

\begin{figure}[t]
\centering
\includegraphics[width=0.55\textwidth]{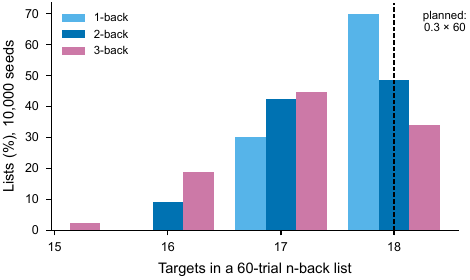}
\caption{Realised number of targets in 60-trial n-back lists generated by the platform for 10{,}000 seeds, by level.
The dashed line marks the planned number.}
\label{fig:generators}
\end{figure}

The trial generators are pure functions of their parameters and of a seeded generator, so their properties can be checked by simulation; for the Stroop and flanker rules the check confirms properties that hold by construction. A script that imports the platform's own modules generated lists with the parameters of the SYNAPSE
protocol (letter n-back at levels 1--3, word and emoji Stroop, arrow and digit flanker) for 10{,}000 seeds
(Fig.~\ref{fig:generators}). Across all n-back lists there were 0 rule
violations, counting non-targets that repeated the stimulus $n$ back, targets that did not, and targets before position
$n$. The realised number of targets lay between 15 and 18 of 60, slightly below
the planned 18, because positions before $n$ cannot be targets. The 600{,}000 word-Stroop trials and the same
number of emoji-Stroop trials contained 0 congruent word--ink pairs, as specified, and the emoji
matched the ink colour in 50.0\% of emoji trials. All flanker lists contained exactly one third each of
congruent, incongruent and neutral trials (0 unbalanced lists, 0 incorrect
answer keys). Generating a 2-back list twice from the same seed gave identical lists in 1000 of
1000 cases, and adjacent seeds gave different lists in 1000 of 1000 cases.

\subsection*{Substitute soundscapes}

\begin{figure}[t]
\centering
\includegraphics[width=\textwidth]{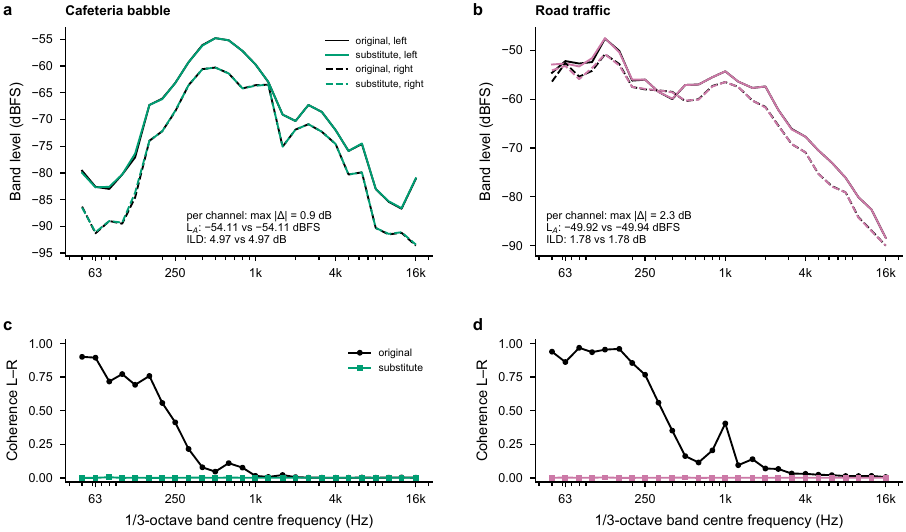}
\caption{Original SYNAPSE soundscape recordings and the spectrum-matched substitutes distributed with the platform.
(a,b)~1/3-octave band levels of the left (solid) and right (dashed) channels. (c,d)~Magnitude-squared coherence between
the two channels, averaged per 1/3-octave band. $L_A$, A-weighted level; ILD, interaural level difference. The recordings
cannot be redistributed; their checksums, levels and mono-mix spectra are in the SYNAPSE dataset\cite{Dataset2026}.}
\label{fig:noise}
\end{figure}

The included tool \texttt{make\_spectrum\_\allowbreak{}matched\_\allowbreak{}noise.py} generates noise for each channel
of a recording. The noise has the same long-term power spectrum as that channel (Welch estimate\cite{Welch1967}, random
phase, circular synthesis so that the file loops without a click) and the same root-mean-square level. Applied to the two
SYNAPSE recordings (Fig.~\ref{fig:noise}), the substitutes reproduce:
\begin{itemize}\setlength{\itemsep}{0pt}
\item the 1/3-octave band levels of each channel between 50~Hz and 16~kHz within 0.9~dB (babble;
mean absolute difference 0.1~dB) and 2.3~dB (traffic; mean
0.2~dB);
\item the A-weighted levels\cite{IEC61672} within 0.02~dB;
\item the interaural level differences, which are equal by construction because the level of each channel is matched.
\end{itemize}
Each channel is synthesised with its own random phase, so the substitutes do not reproduce the correlation between the
two channels. The recordings are strongly coherent below 250~Hz (mean coherence 0.71 for babble and
0.91 for traffic), whereas the substitutes are not (at most 0.01). As a consequence,
the band levels of the mono mix of the two channels differ by up to 2.3~dB (babble) and
3.8~dB (traffic) at low frequencies, and the substitutes sound more diffuse over headphones than the
recordings. They are also stationary and contain no speech or events. They therefore reproduce the spectral and level
characteristics of each channel, but not the spatial image or the content of the soundscapes, and are not perceptual
equivalents of them. The volume setting of the application is a
relative gain, so the level at the ear must be calibrated on the equipment used.

\section*{Discussion}

\textbf{What the platform adds.} Conditions are fields of the session that control the display and the audio, so the same
protocol runs under different environmental conditions without editing tasks, and the condition is stored with every
trial. The event log gives the start, end and outcome of every step, including navigation by the researcher, and the
soundscape assigned to every step. This is the information needed to align task data with environmental and
physiological recordings; in the SYNAPSE study the soundscape change was not time-stamped and had to be reconstructed.
When the sound comes from another device, the moment at which that device actually changes must still be recorded
separately. The protocol, the seed and the application version
are stored with every session, so what each participant saw can be regenerated. Sessions run in current desktop browsers, need no account, and keep participant data on the computer until they are exported. Researchers who do not
program can build and adapt sessions in the designer, and protocols can be shared as files or published with a study.

\textbf{Current use.} Version~1 collected the SYNAPSE dataset\cite{Dataset2026}. Version~2 has not yet been used to
collect data, and no use by other groups is documented. The built-in protocol makes a replication or extension of the
SYNAPSE session possible in other laboratories, for example with other environmental conditions as session fields.

\needspace{6\baselineskip}\textbf{Limitations.}
\begin{itemize}\setlength{\itemsep}{0pt}
\item \emph{Timing has not been validated with external hardware}, for example a photodiode and a response box. The
accuracy of onset and response times on a given display and input device is therefore unknown. Studies that depend on
millisecond precision should measure it on their own equipment, as recommended by timing studies of experiment software\cite{Bridges2020,AnwylIrvine2021}.
\item \emph{Synchronisation} with other devices relies on the computer's clock: there is no trigger, serial or Lab
Streaming Layer\cite{Kothe2025} output. Clocks should be synchronised (for example by NTP), and the alignment is only as good as that
synchronisation.
\item \emph{Browser coverage}: the automated tests run headless desktop engines; mobile browsers and touch input have not
been tested.
\item \emph{Storage}: data are held in browser storage until exported, so sessions must be exported before the browser's
data are cleared. Safari deletes script-written storage of a site after seven days of use without interaction with that
site\cite{WebKitITP}, and a local copy served on another address or port is a separate site with its own storage.
\item \emph{Stimuli}: the answer keys of the counting images are not verifiable, and the shipped soundscapes are noise
substitutes without the spatial image and content of the recordings (see Use cases).
\item \emph{Pacing}: tasks are self-paced, so the time spent under each soundscape differs between participants.
\item \emph{Usability}: the designer and the researcher controls have not been evaluated in a usability study with
researchers other than the author.
\end{itemize}
Planned work includes hardware-based timing validation, marker output for synchronisation with physiological recording
software, and pre-loading of all media of a session for use from the public deployment without a connection.

\section*{Conclusions}

The SYNAPSE platform is a dependency-free, browser-based tool for building and running sessions of cognitive tasks and
questionnaires in indoor-environment research. It combines a no-code designer and a declarative protocol format with
condition-dependent display and audio, reproducible randomisation, local data storage and complete export per session.
It ships the protocol of the SYNAPSE study, whose data and procedure are openly available, and can be adapted to other
environmental conditions and task combinations.

\section*{Code and data availability}
\begin{itemize}\setlength{\itemsep}{0pt}
\item Live application: \url{https://synapse.ptomar.com}
\item Source code: \url{https://github.com/tomarp/synapse-platform} (MIT licence)
\item Archived release described here: \url{https://doi.org/\SwVersionDOI} (version \SwVersion{})\cite{Software2026};
all versions: \url{https://doi.org/\SwConceptDOI}
\item Requirements: a current web browser and, for local use, any static web server; no runtime dependencies. Tests:
Deno (unit tests), Python with Playwright (end-to-end tests)
\item Scripts for the generator check, the storage measurement and the screenshots of this article: \PaperScripts
\item Original SYNAPSE soundscapes (Fig.~\ref{fig:noise}): not redistributable; checksums, levels and mono-mix spectra
in the SYNAPSE dataset\cite{Dataset2026}, file \texttt{stimuli/soundscapes.json} (CC-BY 4.0)
\item Procedure of the SYNAPSE sessions: protocols.io\cite{Protocol2026} (CC-BY 4.0)
\end{itemize}
No new participant data were generated for this article.

\section*{Competing interests}
The author declares no competing interests.

\section*{Acknowledgements}
The author thanks Anna Laura Pisello (University of Perugia) and Pawel Wargocki (Technical University of Denmark) for
supervising the doctoral work in which the SYNAPSE study and this software were developed, Tanmay Dave (Technical
University of Denmark) for recruiting the participants and providing the field-laboratory facilities of the SYNAPSE study,
and the participants of the SYNAPSE study.

\section*{Funding}
This project has received funding from the European Union's Horizon Europe research and innovation programme under the
Marie Sk\l{}odowska-Curie grant agreement No 101073357 (MuSIC). Views and opinions expressed are those of the author only
and do not necessarily reflect those of the European Union or the European Research Executive Agency; neither the
European Union nor the granting authority can be held responsible for them. The funders had no role in study design,
data collection and analysis, decision to publish, or preparation of the manuscript.


\begin{thebibliography}{99}
\small
\bibitem{Torresin2018} Torresin S, Pernigotto G, Cappelletti F, \textit{et al.}: Combined effects of environmental
factors on human perception and objective performance: a review of experimental laboratory works. \textit{Indoor Air.}
2018; \textbf{28}(4): 525--538. \url{https://doi.org/10.1111/ina.12457}
\bibitem{Schweiker2020} Schweiker M, Ampatzi E, Andargie MS, \textit{et al.}: Review of multi-domain approaches to indoor
environmental perception and behaviour. \textit{Build Environ.} 2020; \textbf{176}: 106804.
\url{https://doi.org/10.1016/j.buildenv.2020.106804}
\bibitem{OBrien2020} O'Brien W, Wagner A, Schweiker M, \textit{et al.}: Introducing IEA EBC annex 79: key challenges and
opportunities in the field of occupant-centric building design and operation. \textit{Build Environ.} 2020;
\textbf{178}: 106738. \url{https://doi.org/10.1016/j.buildenv.2020.106738}
\bibitem{WargockiWyon2017} Wargocki P, Wyon DP: Ten questions concerning thermal and indoor air quality effects on the
performance of office work and schoolwork. \textit{Build Environ.} 2017; \textbf{112}: 359--366.
\url{https://doi.org/10.1016/j.buildenv.2016.11.020}
\bibitem{AlHorr2016} Al Horr Y, Arif M, Kaushik A, \textit{et al.}: Occupant productivity and office indoor environment
quality: a review of the literature. \textit{Build Environ.} 2016; \textbf{105}: 369--389.
\url{https://doi.org/10.1016/j.buildenv.2016.06.001}
\bibitem{Kirchner1958} Kirchner WK: Age differences in short-term retention of rapidly changing information.
\textit{J Exp Psychol.} 1958; \textbf{55}(4): 352--358. \url{https://doi.org/10.1037/h0043688}
\bibitem{Owen2005} Owen AM, McMillan KM, Laird AR, \textit{et al.}: N-back working memory paradigm: a meta-analysis of
normative functional neuroimaging studies. \textit{Hum Brain Mapp.} 2005; \textbf{25}(1): 46--59.
\url{https://doi.org/10.1002/hbm.20131}
\bibitem{Stroop1935} Stroop JR: Studies of interference in serial verbal reactions. \textit{J Exp Psychol.} 1935;
\textbf{18}(6): 643--662. \url{https://doi.org/10.1037/h0054651}
\bibitem{Eriksen1974} Eriksen BA, Eriksen CW: Effects of noise letters upon the identification of a target letter in a
nonsearch task. \textit{Percept Psychophys.} 1974; \textbf{16}(1): 143--149. \url{https://doi.org/10.3758/BF03203267}
\bibitem{Peirce2019} Peirce J, Gray JR, Simpson S, \textit{et al.}: PsychoPy2: experiments in behavior made easy.
\textit{Behav Res Methods.} 2019; \textbf{51}(1): 195--203. \url{https://doi.org/10.3758/s13428-018-01193-y}
\bibitem{deLeeuw2015} de Leeuw JR: jsPsych: a JavaScript library for creating behavioral experiments in a Web browser.
\textit{Behav Res Methods.} 2015; \textbf{47}(1): 1--12. \url{https://doi.org/10.3758/s13428-014-0458-y}
\bibitem{Henninger2022} Henninger F, Shevchenko Y, Mertens UK, \textit{et al.}: lab.js: a free, open, online study
builder. \textit{Behav Res Methods.} 2022; \textbf{54}(2): 556--573. \url{https://doi.org/10.3758/s13428-019-01283-5}
\bibitem{Stoet2017} Stoet G: PsyToolkit: a novel web-based method for running online questionnaires and reaction-time
experiments. \textit{Teach Psychol.} 2017; \textbf{44}(1): 24--31. \url{https://doi.org/10.1177/0098628316677643}
\bibitem{AnwylIrvine2020} Anwyl-Irvine AL, Massonni\'e J, Flitton A, \textit{et al.}: Gorilla in our midst: an online
behavioral experiment builder. \textit{Behav Res Methods.} 2020; \textbf{52}(1): 388--407.
\url{https://doi.org/10.3758/s13428-019-01237-x}
\bibitem{Bridges2020} Bridges D, Pitiot A, MacAskill MR, \textit{et al.}: The timing mega-study: comparing a range of
experiment generators, both lab-based and online. \textit{PeerJ.} 2020; \textbf{8}: e9414.
\url{https://doi.org/10.7717/peerj.9414}
\bibitem{AnwylIrvine2021} Anwyl-Irvine A, Dalmaijer ES, Hodges N, \textit{et al.}: Realistic precision and accuracy of
online experiment platforms, web browsers, and devices. \textit{Behav Res Methods.} 2021; \textbf{53}(4): 1407--1425.
\url{https://doi.org/10.3758/s13428-020-01501-5}
\bibitem{Protocol2026} Tomar P, Dave T, Wargocki P, \textit{et al.}: Multimodal assessment of cognitive performance,
physiology and perceived indoor environment under warm and cool lighting and urban soundscapes (SYNAPSE).
\textit{protocols.io.} 2026. \url{https://doi.org/10.17504/protocols.io.m7vznm25rvx1/v1}
\bibitem{Dataset2026} Tomar P, Dave T, Wargocki P, \textit{et al.}: SYNAPSE: cognitive performance, EEG, wrist physiology,
facial thermography and indoor environment under warm and cool LED lighting and urban soundscapes. [Data set].
\textit{Zenodo.} 2026. \url{https://doi.org/10.5281/zenodo.23458777}
\bibitem{Durstenfeld1964} Durstenfeld R: Algorithm 235: Random permutation. \textit{Commun ACM.} 1964; \textbf{7}(7): 420.
\url{https://doi.org/10.1145/364520.364540}
\bibitem{MDNStorage} MDN Web Docs: Storage quotas and eviction criteria. Mozilla. Accessed 2 December 2026.
\url{https://developer.mozilla.org/en-US/docs/Web/API/Storage_API/Storage_quotas_and_eviction_criteria}
\bibitem{Welch1967} Welch PD: The use of fast Fourier transform for the estimation of power spectra: a method based on
time averaging over short, modified periodograms. \textit{IEEE Trans Audio Electroacoust.} 1967; \textbf{15}(2): 70--73.
\url{https://doi.org/10.1109/TAU.1967.1161901}
\bibitem{IEC61672} International Electrotechnical Commission: IEC 61672-1:2013. Electroacoustics -- Sound level meters --
Part 1: Specifications. Geneva: IEC; 2013.
\bibitem{Kothe2025} Kothe C, Shirazi SY, Stenner T, \textit{et al.}: The Lab Streaming Layer for synchronized multimodal
recording. \textit{Imaging Neurosci.} 2025; \textbf{3}: IMAG.a.136. \url{https://doi.org/10.1162/IMAG.a.136}
\bibitem{WebKitITP} Wilander J: Full third-party cookie blocking and more. \textit{WebKit blog.} 24 March 2020.
\url{https://webkit.org/blog/10218/full-third-party-cookie-blocking-and-more/}
\bibitem{Software2026} Tomar P: SYNAPSE experiment platform: cognitive experiments in the browser (version \SwVersion{}).
[Computer software]. \textit{Zenodo.}
2026. \url{https://doi.org/\SwVersionDOI}
\end{thebibliography}
\end{document}